# Observations of Asymmetric Electron-only Magnetic Reconnection in an Isolated Deformation of the Dawn-flank Magnetopause

Xinmin Li[1], Chuanfei Dong[1], Hiroshi Hasegawa[2], Liang Wang[1], B. K. Russell[3], Chi Zhang[1], Jingxuan Zhang[1], Jiawei Gao[1], and Hongyang Zhou[1]

1. *Center for Space Physics, Boston University, Boston, MA 02215, USA*
2. *Institute of Space and Astronautical Science, Japan Aerospace Exploration Agency (JAXA), Sagamihara, Japan*
3. *Department of Astrophysical Sciences, Princeton University, Princeton, New Jersey 08544, USA*

Corresponding authors: X. Li (xli8@bu.edu) and C. Dong (dcfy@bu.edu)

## Key Points

- Asymmetric electron-only reconnection occurs at both boundaries of an isolated dawn-flank magnetopause deformation
- Pressure increase at the trailing edge, a possible vortex arm, and distinct boundary normals suggest an individual KH-associated structure
- Magnetopause deformation can support electron-only reconnection, linking large-scale boundary dynamics to electron-scale energy conversion

# Abstract

Using measurements from the Magnetospheric Multiscale (MMS) spacecraft, we report electron-only reconnection at both boundaries of an isolated dawn-flank magnetopause deformation. The deformation occurs after a broader interval of Kelvin–Helmholtz (KH) wave activity under predominantly southward interplanetary magnetic field conditions. A total pressure increase toward the trailing boundary, a possible vortex-arm signature, and the distinct orientations of its two boundaries support interpreting the isolated deformation as an individual KH wave. At both boundaries, electron-scale current sheets with small magnetic shear angles exhibit localized electron jets, Hall electric and magnetic signatures, and energy conversion, while the ion bulk flow remains nearly unchanged, demonstrating asymmetric electron-only reconnection. KH-related field twisting and flow convergence may contribute to current sheet formation, while foreshock-associated magnetosheath fluctuations may provide additional compression. These observations link larger-scale magnetopause deformation to localized electron-scale reconnection and energy conversion, with potential implications for cross-boundary plasma and magnetic flux transport.

# Plain Language Summary

The magnetopause separates Earth’s magnetic environment from the solar wind. The velocity difference across this boundary can generate Kelvin–Helmholtz (KH) waves that deform the magnetopause. Using observations from the Magnetospheric Multiscale mission, we study an isolated deformation at the dawn flank. Its pressure variation and differently oriented boundaries support its interpretation as an individual KH wave. Narrow electron-scale current sheets occur at both boundaries. Within each current sheet, electrons form localized jets and exchange energy with the electromagnetic field, while the ion flow remains nearly unchanged. These signatures demonstrate electron-only magnetic reconnection, in which magnetic field lines rearrange without an ion response. KH-driven flows may compress the trailing current sheet, while turbulence originating upstream of Earth’s bow shock may provide additional compression at the leading boundary. These findings connect large-scale magnetopause deformation to electron-scale energy conversion and plasma transport.

# 1. Introduction

The Kelvin–Helmholtz instability (KHI) is a shear-flow instability that develops at an interface between plasmas with different bulk velocities [*Chandrasekhar*, 1961; *Lau and Liu*, 1980; *Miura and Pritchett*, 1982]. At a planetary magnetopause, the shocked solar-wind plasma in the magnetosheath flows rapidly past the comparatively stagnant magnetospheric plasma, making the flank regions particularly favorable for KHI development [*Foullon et al.*, 2008; *WY Li et al.*, 2012; *Sundberg et al.*, 2012; *Walker*, 1981; *Yan et al.*, 2026; *Zhang et al.*, 2026b]. As the instability grows, the magnetopause is deformed into propagating boundary waves that promote plasma mixing and the transport of mass, momentum, and energy across the boundary [*Hasegawa et al.*, 2004; *Hasegawa et al.*, 2006; *Nakamura and Daughton*, 2014; *Nakamura et al.*, 2008; *Pu and Kivelson*, 1983]. At Earth, the development and structure of magnetopause KH waves depend strongly on the orientation of the interplanetary magnetic field (IMF). Most terrestrial KH events have been reported under northward IMF [*Kavosi and Raeder*, 2015; *Rice et al.*, 2022], although KH waves have also been observed under southward IMF conditions [*Blasl et al.*, 2022; *Hwang et al.*, 2011; *T Li et al.*, 2023a].

As a KH wave develops, its crests and troughs bend the magnetopause and locally compress the boundary plasma, thereby thinning and intensifying the magnetopause current layer [*Ferro et al.*, 2024; *Hasegawa et al.*, 2009; *Nakamura et al.*, 2022]. A single KH wave may consequently be bounded by two distinct current sheets: the leading current sheet at the forward-propagating (tailward) edge of the wave and the trailing current sheet at its rearward (sunward) edge. Such current sheets provide favorable conditions for magnetic reconnection, and previous observations have reported ion-coupled reconnection in magnetopause current sheets driven by KH waves [*Eriksson et al.*, 2016; *Hasegawa et al.*, 2009; *Wenya Li et al.*, 2016; *V Wilder et al.*, 2023]. Moreover, the location and geometry of KH-associated reconnection depend on the IMF orientation. Under northward IMF, reconnection has often been reported in trailing current sheets, whereas under southward IMF, reconnection may occur at both leading and trailing current sheets [*T Li et al.*, 2023a]. Reconnection in these KH-generated current sheets can change the topology of the boundary magnetic field and provide an additional pathway for magnetosheath plasma, magnetic flux, and energy to enter the magnetosphere, thereby enhancing cross-boundary transport during KHI.

Electron-only reconnection is a reconnection regime first identified in observations from the Magnetospheric Multiscale (MMS) mission, in which electrons carry the reconnecting current and outflow while the ions remain largely decoupled from the reconnection process [*Phan et al.*, 2018; *R Wang et al.*, 2018]. Since its identification by MMS, electron-only reconnection has been widely observed in Earth’s magnetosphere and in laboratory plasmas [*Hu et al.*, 2026; *X Li et al.*, 2023b; *Shi et al.*, 2023; *Stawarz et al.*, 2022; *S Wang et al.*, 2020; *Zhou et al.*, 2021]. Electron-only reconnection has been observed in KH-induced turbulent mixing regions [*Blasl et al.*, 2023], where the reconnecting current sheet formed within a lower hybrid wave active mixing layer rather than in a deformed magnetopause current sheet formed or thinned by KH waves. Using MMS measurements, we report electron-only reconnection in two asymmetric electron-scale current sheets bounding an isolated magnetopause deformation. The available evidence favors a KH-wave interpretation of the deformation. These observations suggest that KH-associated deformation may help form or thin current sheets to electron scales, providing favorable conditions for electron-only reconnection and potentially contributing to cross-boundary plasma and magnetic flux transport.

## 2. Instrumentation

We use 1-min interplanetary solar wind data from the OMNI database, propagated to the bow-shock nose, to characterize the large-scale upstream conditions. MMS measurements include magnetic field, electric field, and plasma data. The Fluxgate Magnetometer (FGM) and Electric Double Probe (EDP) provide magnetic and electric fields, respectively. FGM data are sampled at 32 Hz in fast-survey mode and 128 Hz in burst mode [*Russell et al.*, 2016], whereas EDP data are sampled at 128 and 8,192 Hz [*Ergun et al.*, 2016; *Lindqvist et al.*, 2016], respectively. Ion and electron distributions and moments are obtained from the Fast Plasma Investigation (FPI) at 4-s cadence in fast-survey mode and at burst mode cadences of 150 ms for ions and 30 ms for electrons [*Pollock et al.*, 2016]. We further use Geotail observations to characterize the simultaneous foreshock activity. Magnetic-field measurements are obtained from the Magnetic Field Experiment (MGF) at a cadence of 3 s [*Kokubun et al.*, 1994], and directional ion energy-time spectrograms are provided by the Low Energy Particle experiment (LEP) [*Mukai et al.*, 1994].

# 3. Observations and Analysis

## 3.1 Overview of KH Waves at the Dawn-Flank Magnetopause

Figure 1 shows the large-scale solar wind conditions and MMS1 observations from 17:30 to 20:20 UT on 24 April 2021. The OMNI IMF data (Figure 1a) show the upstream conditions in geocentric solar ecliptic (GSE) coordinates. $\mathrm{B_z}$ is predominantly southward during the early interval (17:45–19:22 UT) and becomes close to zero or weakly northward after approximately 19:22 UT. Thus, the event evolves under changing IMF conditions rather than under a steady northward- or southward-IMF configuration. Because OMNI data represent conditions at the bow-shock nose, a propagation delay of several minutes must be considered when comparing them with MMS observations at the flank magnetopause.

During this interval, MMS1 is located near the dawn-flank magnetopause, moving from [-1.0, -15.9, 5.4] $\mathrm{R_E}$ to [-0.2, -18.1, 5.1] $\mathrm{R_E}$, where $\mathrm{R_E}$ denotes the Earth radius. From 17:30 to 18:10 UT, MMS resides on the magnetospheric side of the magnetopause, as indicated by the low-density and hot plasma population (Figures 1c–1e), and weak ion bulk flow (Figure 1g). After approximately 18:10 UT, MMS enters the magnetosheath side of the magnetopause, where the particle spectra shift to lower characteristic energies, the density increases, and the average ion temperature decreases. This transition is accompanied by a predominantly negative $\mathrm{B_z}$ component and a strong tailward ion flow, with $\mathrm{V}_{i,x}$ approaching -300 km/s (Figure 1g). The negative $\mathrm{B_z}$ measured in the magnetosheath is consistent with the OMNI observations, supporting southward IMF conditions during this interval. After approximately 19:32 UT, MMS remains predominantly in dense, cool, and fast-flowing magnetosheath plasma. During this period, $\mathrm{B_z}$ weakens and occasionally turns positive. Some positive $\mathrm{B_z}$ excursions coincide with brief encounters with magnetospheric-like plasma, including the crossing examined below. Others occur within magnetosheath-like plasma, consistent with the weakening and occasional northward turning of IMF $\mathrm{B_z}$ in the OMNI data (Figure 1a, after 19:22 UT).

In addition to the overall magnetopause transition, MMS repeatedly encounters brief intervals of alternating magnetospheric and magnetosheath plasma, accompanied by coordinated changes in plasma density and temperature, magnetic field orientation, and ion bulk flow. Localized increases in total pressure are also observed during these intervals (Figure 1h). These signatures are consistent with crossings of KH waves, which are commonly observed at the dawn-flank magnetopause [*Kavosi and Raeder*, 2015; *Rice et al.*, 2022]. As illustrated in Figure 2, KH waves can deform the magnetopause, allowing MMS to cross the boundary repeatedly and sample plasma on both sides. Unlike the quasi-periodic KH wave trains commonly observed under northward IMF, the crossings in this event are irregular, particularly after 18:30 UT. This irregularity may reflect the predominantly southward IMF, under which KH waves have been reported to be less coherent and more intermittent [*Blasl et al.*, 2022; *Hwang et al.*, 2011].

### 3.2 An Isolated Magnetopause Deformation and Its Possible Association With a KH Wave

Within the broader KH-wave interval, we focus on a relatively isolated structure observed from 19:48 to 19:49 UT, highlighted in gray in Figure 1 and shown in detail in Figure 3. At approximately 19:48:09 UT, MMS crosses from magnetosheath-like boundary-layer plasma into the magnetosphere, where the lower-energy, denser ion and electron populations are replaced by hotter, more tenuous magnetospheric populations (Figures 3b, 3c, and 3f), and the fast tailward ion flow is reduced (Figure 3e). At approximately 19:48:39 UT, MMS returns to the boundary layer, as indicated by the reappearance of the lower-energy particle populations and fast tailward ion flow. These opposite plasma transitions define the two inner boundaries of the isolated magnetopause deformation. The magnetic transition, however, occurs over a longer interval. $B_z$ begins to increase gradually at approximately 19:47:50 UT, before the leading inner-boundary crossing at 19:48:09 UT, and begins to decrease at approximately 19:48:40 UT, just after the trailing crossing (Figures 3a and 3d). This separation is consistent with the presence of a low-latitude boundary layer (LLBL, indicated by the magenta bars in Figures 3a and 3b), where magnetosheath-like plasma persists on the magnetospheric side of the broader magnetic transition. Its inner boundary separates the cooler, denser boundary-layer plasma from the hotter, more tenuous magnetospheric plasma [*Øieroset et al.*, 2015]. KH-driven transport and mixing, as well as larger-scale magnetopause reconnection, may contribute to the formation or modification of this layer [*Hasegawa et al.*, 2004].

From the leading to the trailing edge, the total pressure increases from approximately 0.3 nPa to about 0.37 nPa and reaches its expected maximum near the trailing edge (Figure 3f), consistent with plasma compression resulting from the convergence of plasma flows toward the trailing edge of a KH wave [*Kieokaew et al.*, 2018; *Otto and Fairfield*, 2000]. Furthermore, while MMS is on the magnetospheric side of the structure, a brief magnetosheath-like plasma population appears between 19:48:13 and 19:48:16 UT: the ion and electron energies decrease and the plasma density increases (Figures 3b, 3c, and 3f). This localized intrusion may be associated with a vortex arm, in which dense magnetosheath plasma is entrained toward the interior of a KH vortex [*Blasl et al.*, 2022; *Hasegawa et al.*, 2004; *Nakamura et al.*, 2022].

The two sharp magnetosphere–magnetosheath transitions at approximately 19:48:09 and 19:48:39 UT mark the leading and trailing boundaries of the KH wave, respectively. The associated magnetic field rotations and enhanced current densities (Figures 3d and 3h) identify these boundaries as intense magnetopause current sheets formed or intensified by magnetopause deformation. Four-spacecraft timing [*Schwartz*, 1998] analysis yields markedly different current-sheet normals in GSE coordinates: $\mathrm{n}_{\mathrm{leading}} = [-0.0967,\ -0.9306,\ 0.3531]$ and $\mathrm{n}_{\mathrm{trailing}} = [0.9442, -0.2954, -0.1459]$, as schematically illustrated in the upper-right panel of Figure 2. For comparison, the representative large-scale magnetopause normal obtained from the Shue model [*Shue et al.*, 1998] is $\mathrm{n}_0 = [0.504,\ -0.641,\ 0.5793]$. The angles between the leading and trailing current-sheet normals and $\mathrm{n}_0$ are approximately 41° and 55°, respectively, while the angle between the two sheet normals is approximately 82°. These distinct orientations show that the leading and trailing boundaries are tilted in different local directions, consistent with strong KH deformation of the magnetopause. We next examine these two current sheets and demonstrate that electron-only reconnection occurs at both of them.

### 3.3 Electron-only Reconnection at the Leading and Trailing Current Sheets

Because the normal directions of the leading and trailing current sheets differ substantially, we analyze their reconnection signatures separately in independently determined local current coordinate systems (LMN). For each current sheet, the LMN coordinate system is determined using the hybrid minimum variance analysis (HMVA) [*Gosling and Phan*, 2013; *Stawarz et al.*, 2022; *Zhang et al.*, 2026a] method: $\mathbf{N} = (\mathbf{b}_1 \times \mathbf{b}_2)/|\mathbf{b}_1 \times \mathbf{b}_2|$, $\mathbf{M} = (\mathbf{L}_{\mathrm{max}} \times \mathbf{N})/|\mathbf{L}_{\mathrm{max}} \times \mathbf{N}|$, $\mathbf{L} = \mathbf{M} \times \mathbf{N}$, where $\mathbf{b}_1$ and $\mathbf{b}_2$ are the magnetic field directions on the two sides of the current sheet, and $\mathbf{L}_{max}$ is the maximum variance direction obtained from the minimum variance analysis (MVA) [*Sonnerup and Scheible*, 1998] based on the magnetic field data over the current sheet crossing. For the leading current sheet, the resulting directions in GSE coordinates are **L** = [0.946, 0.079, 0.316], **M** = [-0.324, 0.301, 0.897], and **N** = [-0.024, -0.951, 0.310]. For the trailing current sheet, they are **L** = [-0.290, -0.956, -0.041], **M** = [0.124, -0.080, 0.989], and **N** = [-0.949, 0.282, 0.142]. The HMVA normal directions agree closely with the corresponding normal directions obtained from four-spacecraft timing method (see Section 3.2), with angular differences of approximately 5° and 1° for the leading and trailing current sheets, respectively. This agreement supports the reliability of the local normal directions and the LMN coordinate systems used for the two current sheets.

Figure 4 presents the leading and trailing current sheets in the left and right columns, respectively. At the leading current sheet, MMS crosses from the denser magnetosheath-like plasma in the LLBL into the hotter and more tenuous magnetospheric plasma (Figure 4a1). The reconnecting magnetic field $\mathrm{B_L}$ changes from −4.3 to 9.5 nT, while the electron density decreases from 2.1 to 0.7 $\mathrm{cm^{-3}}$, demonstrating the asymmetric nature of the current sheet. A guide field ($\mathrm{B_M}$, green trace in Figure 4b1) of approximately 18 nT persists throughout the crossing, corresponding to a magnetic shear angle of approximately 41°. Near the center of the current sheet, $\mathrm{B_M}$ exhibits a positive enhancement relative to the background guide field, consistent with the unipolar Hall magnetic field perturbation expected in asymmetric reconnection [*Pritchett*, 2008; *Shay et al.*, 2016]. Four-spacecraft timing gives a current sheet velocity of approximately 175 km/s along the normal direction. With a duration of approximately 0.26 s, indicated by the pink shaded interval, the thickness of the current sheet is estimated to be about 45 km, corresponding to approximately 12 $\mathrm{d_{e,msh}}$ or 7 $\mathrm{d_{e,msp}}$, where $\mathrm{d_{e,msh}}$ and $\mathrm{d_{e,msp}}$ are the electron inertial lengths calculated from the magnetosheath and magnetospheric densities, respectively.

Figures 4c1–4e1 show the three components of the ion (black step lines) and electron (colored lines) bulk velocities. The ion velocity remains nearly unchanged in all three directions, suggesting no ion flow response to the current sheet. By contrast, the electron velocity exhibits localized

variations in all three LMN components. The electron jet, $V_{eL}$, reaches approximately 400 km/s relative to the background ion flow, about $3.7V_A$ ($V_A$ is the asymmetric ion Alfvén speed, defined as $V_A = \sqrt{\frac{B_{L1}B_{L2}}{\mu m_i} / \frac{n_2 B_{L1} + n_1 B_{L2}}{B_{L1} + B_{L2}}}$, where $B_{L1}$ and $B_{L2}$ are the magnitudes of the reconnecting magnetic fields and $n_1$ and $n_2$ are the number densities on the two sides of the current sheet [*Cassak and Shay*, 2007]). The positive $V_{e,L}$ jet is accompanied by a negative $B_N$ enhancement, indicating that MMS crosses an electron outflow region on the +L side of the X-line.

The enhanced $V_{e,M}$ carries the current and produces a pronounced $J_M$ peak (Figure 4h1). Relative to the local ion flow, $V_{e,N}$ is negative on the magnetosheath side and positive on the magnetospheric side, indicating electron flows toward the center of the current sheet on both sides, consistent with reconnection inflows. The $J_M$ peak is displaced toward the magnetospheric side from the $B_L$ reversal, consistent with asymmetric magnetopause reconnection, where the strongest current occurs on the magnetospheric side, rather than at the magnetic neutral sheet [*J L Burch et al.*, 2016; *Cassak and Shay*, 2007; *Shay et al.*, 2016; *R Wang et al.*, 2017].

The normal electric field, $E_N$, in the local ion rest frame exhibits a unipolar structure directed from the magnetosphere toward the magnetosheath (Figure 4f1), consistent with the Hall electric field expected in asymmetric reconnection [*J L Burch et al.*, 2016; *R Wang et al.*, 2017]. Strong electric field fluctuations are superposed on this structure and account for much of the difference between $E_{\perp,N}$ and $-(V_e \times B)_N$ near the center of the current sheet. The resulting fluctuations in the nonideal electric field contribute to the rapid changes in sign of $J \cdot (E + V_e \times B)$ (Figure 4i1), indicating bidirectional energy transfer between the electromagnetic field and the plasma. Although electric field uncertainties primarily affect the parallel contribution, the main positive and negative peaks in the perpendicular contribution remain distinguishable from zero within the estimated uncertainty ranges. Similar alternating energy-conversion signatures have previously been observed during reconnection [*J Burch et al.*, 2018; *Genestreti et al.*, 2022; *X Li et al.*, 2022a; *X Li et al.*, 2022b; *R Wang et al.*, 2017]. The origin of the electric field fluctuations and their role in energy conversion will be examined in a separate study. No pronounced electron agyrotropy, as quantified using $Q^{0.5}$ [*Swisdak*, 2016], is observed within the current sheet (Figure 4j1). The localized electron outflow without a corresponding ion outflow, together with the Hall signatures, supports the identification of electron-only reconnection at the leading current sheet, as illustrated in Figure 2.

The trailing current sheet shows a similar asymmetric structure but the opposite plasma transition, from the magnetosphere into the magnetosheath (Figure 4a2). The density increases from 0.55 to 2.2 $\mathrm{cm}^{-3}$ as $\mathrm{B_L}$ changes from −7.0 to 4.0 nT, while an approximately 20 nT guide field (a magnetic shear angle of approximately 31°) and a positive Hall-field enhancement persist (Figure 4b2). A timing velocity of 148 km/s and a duration of 0.26 s give a thickness of approximately 38 km, corresponding to approximately 5 $\mathrm{d_{e,msp}}$ or 11 $\mathrm{d_{e,msh}}$. Here, $\mathrm{d_{e,msp}}$ and $\mathrm{d_{e,msh}}$ are the local electron inertial lengths calculated using the magnetospheric and magnetosheath densities on the two sides of the trailing current sheet, respectively.

Similar to the leading current sheet, the ion velocity remains nearly unchanged, whereas localized electron flows appear within the trailing current sheet (Figures 4c2–4e2). $\mathrm{V_{e,L}}$ exhibits a negative jet with a speed of approximately 800 km/s ($9\mathrm{V_A}$, where $\mathrm{V_A}$ is calculated using the magnetic field and plasma densities on the two sides of the trailing current sheet) relative to the local ion flow, while the enhanced $\mathrm{V_{e,M}}$ carries the current within the current sheet (Figure 4h2). Electric field fluctuations are stronger at the trailing current sheet than at the leading current sheet. Despite these fluctuations, $\mathrm{E_N}$ retains an overall negative value (Figure 4g2), consistent with the Hall electric field expected in asymmetric reconnection [*J L Burch et al.*, 2016; *R Wang et al.*, 2017]. As at the leading current sheet, a nonideal electric field, indicated by the difference between $\mathrm{E_\perp}$ and $-(\mathrm{V_e} \times \mathrm{B})$, and strong positive and negative $\mathrm{J} \cdot (\mathrm{E} + \mathrm{V_e} \times \mathrm{B})$ are also observed within the trailing current sheet (Figures 4g2 and 4i2), indicating electron demagnetization and intense energy conversion here. Electron agyrotropy is also weak at the trailing current sheet, although a modest enhancement relative to the surrounding plasma is observed (Figure 4j2). Therefore, these observations demonstrate that electron-only reconnection occurs at both the leading and trailing current sheets.

## 4. Discussion and Conclusions

In this study, MMS observes electron-only reconnection in two electron-scale current sheets at the inner boundaries of an isolated deformation of the dawn-flank magnetopause near 19:48 UT.

Earlier in the event, MMS observed a series of more nearly periodic magnetopause crossings at 18:00–18:30 UT, consistent with KH-wave activity. For the isolated deformation itself, the pressure enhancement toward the trailing boundary, a possible vortex-arm signature, and the markedly different orientations of its two boundaries support its interpretation as an individual KH wave. The relatively isolated appearance of this structure may reflect the irregular and intermittent development of KH waves previously reported under southward IMF conditions [*Hwang et al.*, 2011; *Rice et al.*, 2022].

Although the observations support a KH-wave interpretation, other mechanisms can also produce similar magnetopause deformation. Localized magnetosheath pressure disturbances or high-speed jet impacts can also excite surface waves with boundary properties similar to those of KH waves [*Archer et al.*, 2019; *D Sibeck*, 1990; *D G Sibeck and Lee*, 2024]. In our event, when MMS encounters the deformation, the IMF is more radial (Figure 1a), Geotail detects upstream foreshock activity at the same time (Figure S1), and MMS observes enhanced energetic ion fluxes and fluctuations in the magnetosheath magnetic field and density (Figures 1c, 1e, and 1f). These observations suggest that MMS is downstream of a quasi-parallel bow shock, where foreshock-related pressure disturbances and magnetosheath high-speed jets can arise and perturb the magnetopause [*Chen et al.*, 2021]. However, OMNI shows no pronounced solar wind dynamic pressure pulse (Figure 1b), and MMS does not observe a clear pressure pulse or high-speed jet near the crossing. The available observations thus provide no direct evidence of a pressure disturbance driving the deformation, whereas the possible vortex-arm signature is more suggestive of KH development. Moreover, foreshock-driven velocity fluctuations in the magnetosheath may also have provided seed perturbations for the KH instability at the magnetopause [*Nykyri et al.*, 2017]. Overall, the observations favor a KH-wave interpretation, although a pressure-driven surface wave cannot be completely excluded.

Within this larger-scale magnetopause deformation, electron-scale reconnecting current sheets occur at both inner boundaries. Their formation may involve KH-related field twisting and flow convergence, while foreshock-associated fluctuations may provide additional compression at the leading boundary. Both current sheets have strong guide fields and small magnetic shear angles of approximately 31°–41°. Strong guide fields can distort the Hall field geometry, producing asymmetric electric and magnetic perturbations [*X Li et al.*, 2025; *H W Wang et al.*, 2023]. They can also help maintain electron magnetization within the current sheet, making agyrotropic features less pronounced [*Victoria Wilder et al.*, 2018], consistent with the weak agyrotropy observed here. An elongated EDR extending into the reconnection exhaust has also been observed under strong guide-field conditions [*S Wang et al.*, 2021]. The enhanced ion flows over the broader crossing (Figure 3e) may reflect KH-related flow deflection or outflows from larger-scale reconnection elsewhere along the magnetopause. Within the two electron-scale current sheets, however, localized electron jets without a corresponding resolved ion outflow, together with the magnetic field structure and intense energy conversion, support the identification of electron-only reconnection.

In summary, MMS observes electron-only reconnection at both boundaries of an isolated dawn-flank magnetopause deformation, with multiple signatures consistent with a KH-wave interpretation. These results link larger-scale magnetopause deformation to localized electron-scale reconnection and energy conversion.

# Figures and Figure Captions

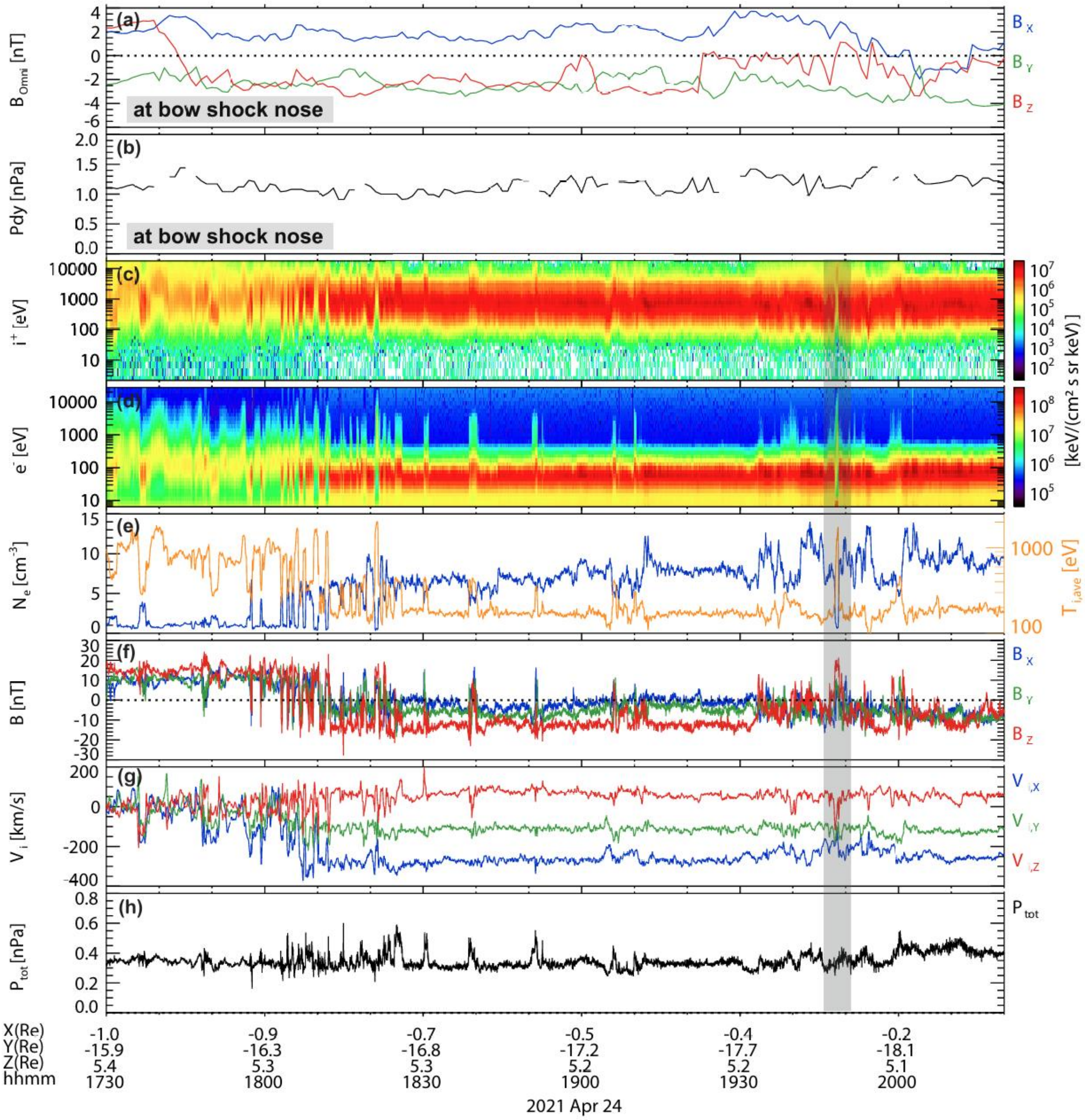

**Figure 1. Solar-wind conditions and an overview of the KH waves observed by MMS1 at the dawn-flank magnetopause.** (a) Interplanetary magnetic field from OMNI, propagated to the bow-shock nose. (b) solar wind dynamic pressure. (c and d) Omnidirectional differential energy fluxes of ions and electrons, respectively. (e) Electron number density (blue trace) and average ion temperature (yellow trace). (f) Magnetic field. (g) Ion bulk velocity. (h) Total pressure. All of the vector data are presented in GSE coordinates. The gray-shaded interval indicates the interval containing the selected KH wave for detailed analysis and a zoomed-in view in Figure 3.

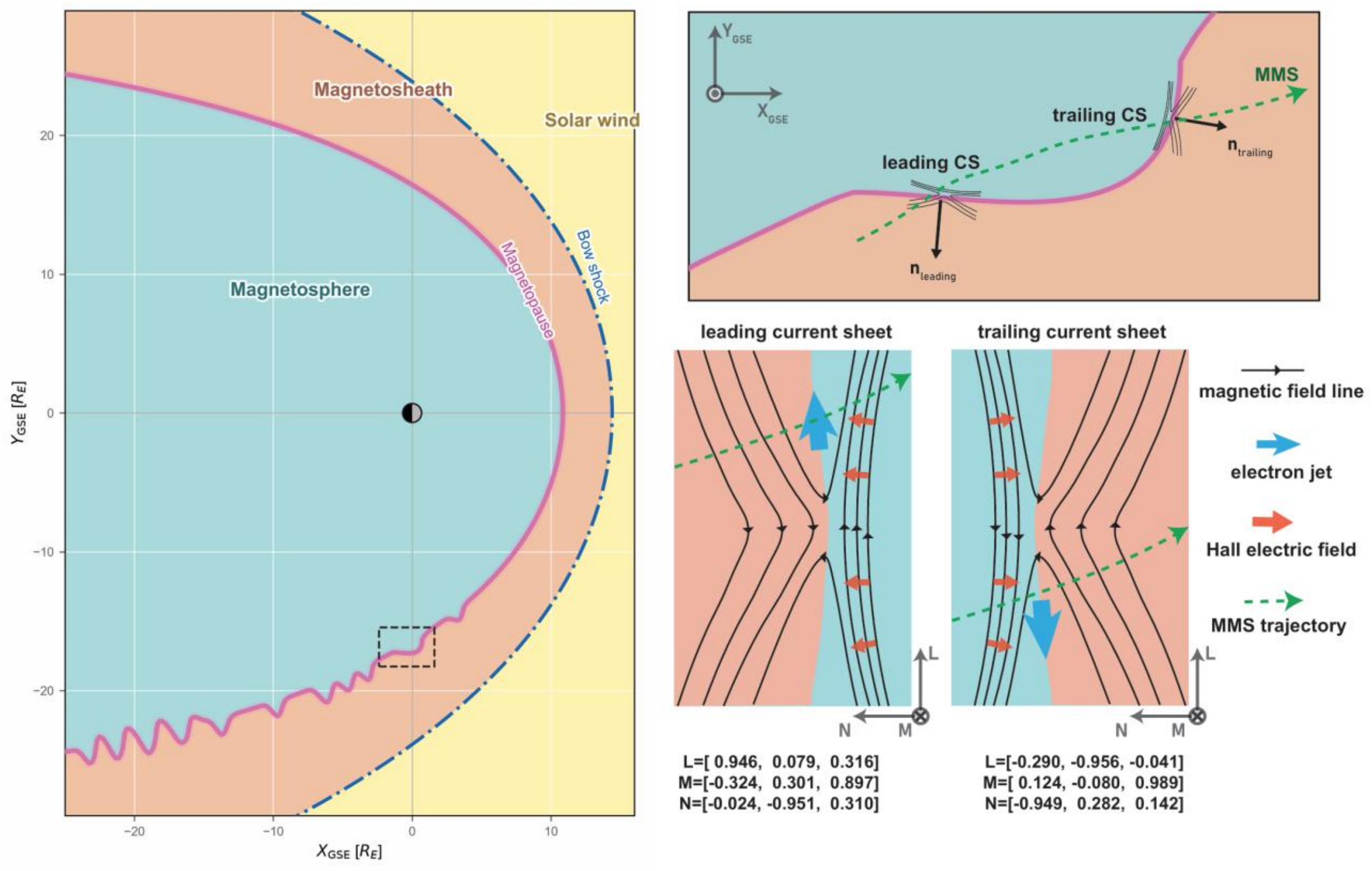

**Figure 2. Event location and schematic reconnection geometries.** The left panel shows the MMS location at the dawn-flank magnetopause in the $\mathrm{XY_{GSE}}$ plane. The dashed box is enlarged in the upper-right panel, showing the deformed magnetopause, MMS trajectory, and two current sheets. The lower panels illustrate their local reconnection geometries, with the corresponding LMN unit vectors listed below.

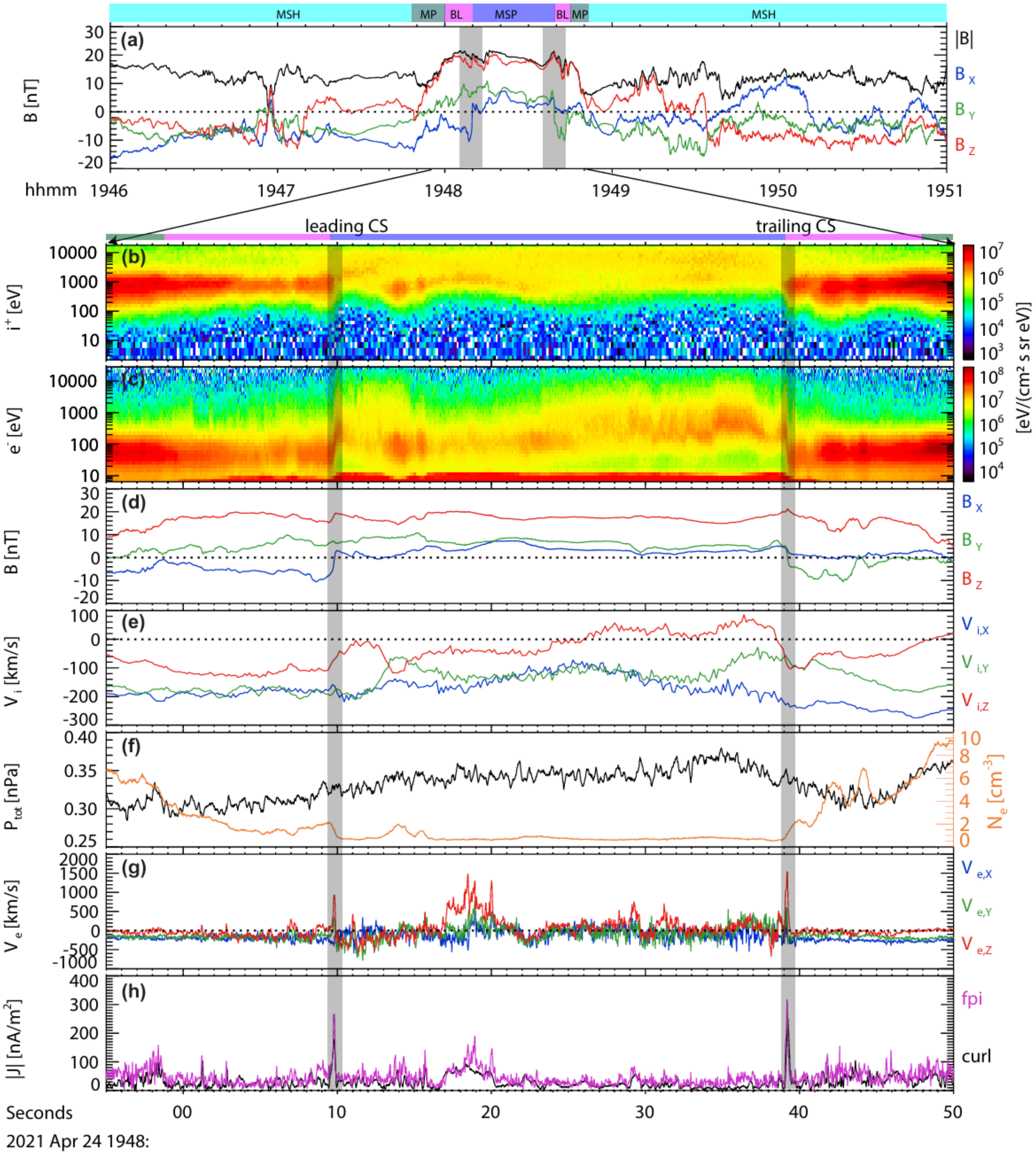

**Figure 3. Overview of the KH wave and the two current sheet crossings in GSE coordinates.** (a) Magnetic field magnitude and components in GSE coordinates. (b) and (c) Omnidirectional differential energy fluxes of ions and electrons, respectively. (d) Magnetic field. (e) ion bulk velocity. (f) Total pressure and number density. (g) Electron bulk velocity. (h) Current-density magnitude calculated from FPI moments (magenta) and the curlometer technique (black). The two gray-shaded intervals mark the leading and trailing current sheets, respectively. The colored bars above panels (a) and (b) indicate the approximate locations of the magnetosheath (MSH; cyan), magnetopause (MP; gray), low-latitude boundary layer (BL; magenta), and magnetosphere (MSP; blue).

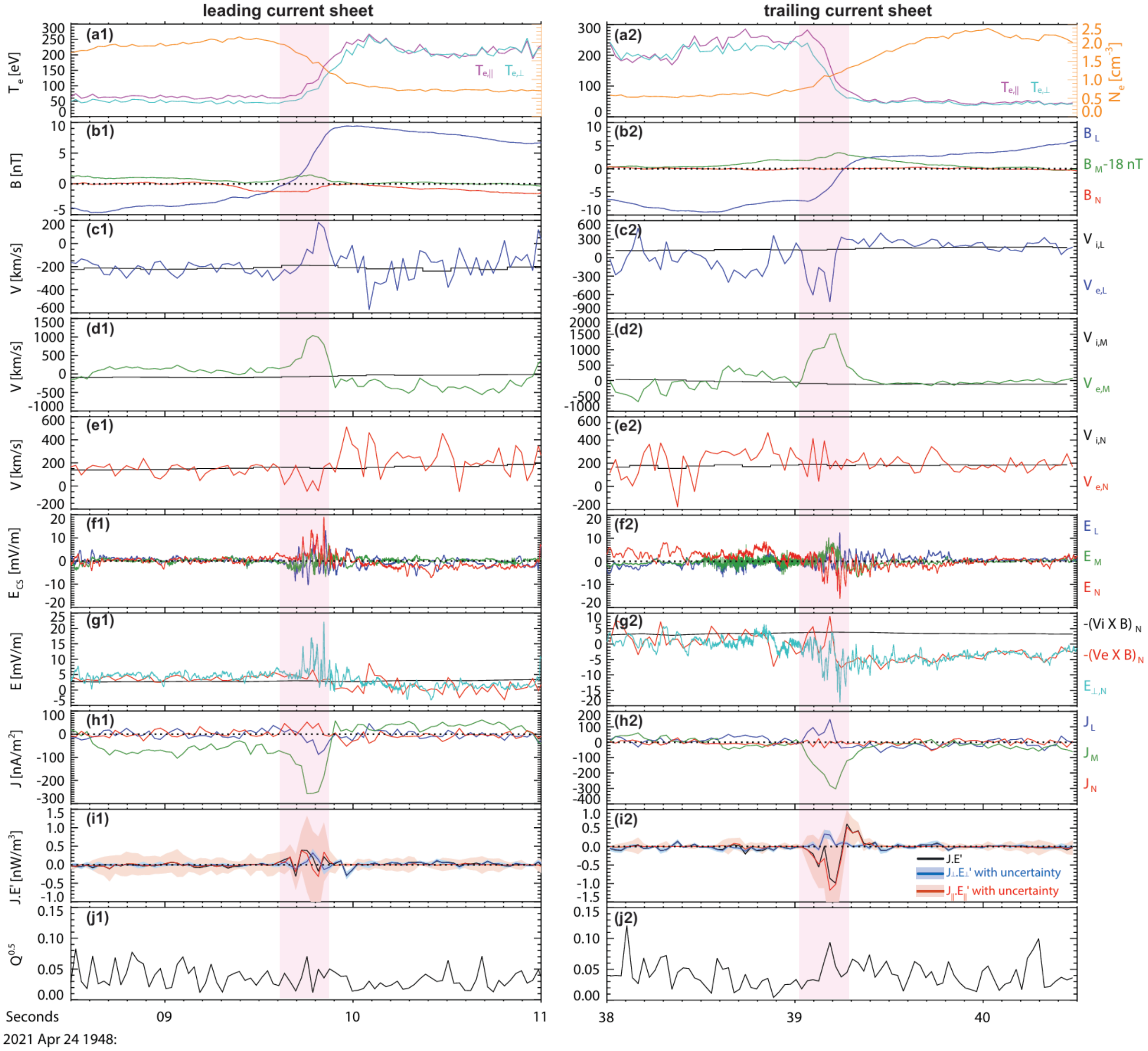

**Figure 4. Local observations at the leading and trailing current sheets.** The left column shows observations from the leading current sheet: (a1) Parallel and perpendicular electron temperatures and electron number density. (b1) Magnetic field. The $B_M$ component is shifted by 18 nT for display. (c1)–(e1) Three components of Ion (step curves) and electron bulk velocity . (f1) Electric field in the local ion rest frame. (g1) Perpendicular electric field $\mathbf{E}_{\perp}$**,** $-(\mathbf{V_e} \times \mathbf{B})$, and $-(\mathbf{V_i} \times \mathbf{B})$ in N direction. (h1) Current density. (i1) Energy dissipation rate $J \cdot (E + V_e \times B)$ (black) and its perpendicular (blue) and parallel (red) components. The blue and red shading indicates the respective uncertainties propagated from the FPI density and velocity uncertainties and the estimated EDP electric field uncertainties. (j1) electron agyrotropy parameter $Q^{0.5}$. The right

column shows observations from the trailing current sheet in the same format, but in its independently determined LMN coordinate system.

## Acknowledgments

This work is supported by DOE grant DE-SC0024639, NSF Grant AGS-2438328, and Alfred P. Sloan Research Fellowship. The work by H.H. was supported by a JSPS Grant-in-aid for Scientific Research KAKENHI 25K07256. We thank the entire MMS team and instrument principal investigators for providing and calibrating data.

## Open Research

The OMNI [*Papitashvili*, 2020] data are available from NASA’s Space Physics Data Facility through OMNIWeb (https://omniweb.gsfc.nasa.gov/). All the MMS data used in this work are available at the MMS data center (https://lasp.colorado.edu/mms/sdc/public/about/browse-wrapper/). The Geotail data are publicly available through the DARTS Geotail archive (https://darts.isas.jaxa.jp/datasets/darts:geotail-data) at ISAS/JAXA. The event-specific Geotail data products used in Figure S1 were provided by Hiroshi Hasegawa. The data have been analyzed and plotted using the SPEDAS software (Version 6.0) [*Angelopoulos et al.*, 2019], which can be downloaded via the Downloads and Installation page (http://spedas.org/blog/).

## Conflict-of-interest statement

The authors have no conflicts of interest to disclose.

**References:**

Angelopoulos, V., P. Cruce, A. Drozdov, E. Grimes, N. Hatzigeorgiu, D. King, D. Larson, J. Lewis, J. McTiernan, and D. Roberts (2019), The space physics environment data analysis system (SPEDAS), *Space Sci Rev*, *215*, 1-46.

Archer, M., H. Hietala, M. D. Hartinger, F. Plaschke, and V. Angelopoulos (2019), Direct observations of a surface eigenmode of the dayside magnetopause, *Nat Commun*, *10*(1), 615.

Blasl, K. A., T. Nakamura, R. Nakamura, A. Settino, H. Hasegawa, Z. Vörös, M. Hosner, D. Schmid, M. Volwerk, and O. W. Roberts (2023), Electron‐scale reconnecting current sheet formed within the lower‐hybrid wave‐active region of Kelvin‐Helmholtz waves, *Geophys Res Lett*, *50*(19), e2023GL104309.

Blasl, K. A., T. K. Nakamura, F. Plaschke, R. Nakamura, H. Hasegawa, J. E. Stawarz, Y.-H. Liu, S. Peery, J. Holmes, and M. Hosner (2022), Multi-scale observations of the magnetopause Kelvin–Helmholtz waves during southward IMF, *Phys Plasmas*, *29*(1).

Burch, J., R. Ergun, P. Cassak, J. Webster, R. Torbert, B. Giles, J. Dorelli, A. Rager, K. J. Hwang, and T. Phan (2018), Localized oscillatory energy conversion in magnetopause reconnection, *Geophys Res Lett*, *45*(3), 1237-1245.

Burch, J. L., et al. (2016), Electron-scale measurements of magnetic reconnection in space, *Science*, *352*(6290), doi:10.1126/science.aaf2939.

Cassak, P., and M. Shay (2007), Scaling of asymmetric magnetic reconnection: General theory and collisional simulations, *Phys Plasmas*, *14*(10).

Chandrasekhar, S. (1961), *Hydrodynamic and hydromagnetic stability*, Oxford University Press.

Chen, L. J., J. Ng, Y. Omelchenko, and S. Wang (2021), Magnetopause reconnection and indents induced by foreshock turbulence, *Geophys Res Lett*, *48*(11), e2021GL093029.

Ergun, R. E., et al. (2016), The Axial Double Probe and Fields Signal Processing for the MMS

Mission, *Space Sci Rev*, *199*(1-4), 167-188, doi:10.1007/s11214-014-0115-x.

Eriksson, S., B. Lavraud, V. Wilder, J. Stawarz, B. L. Giles, J. Burch, W. Baumjohann, R. E. Ergun, P. A. Lindqvist, and W. Magnes (2016), Magnetospheric Multiscale observations of magnetic reconnection associated with Kelvin‐Helmholtz waves, *Geophys Res Lett*, *43*(11), 5606-5615.

Ferro, S., M. Faganello, F. Califano, and F. Bacchini (2024), Comparative simulations of Kelvin–Helmholtz induced magnetic reconnection at the Earth's magnetospheric flanks, *Phys Plasmas*, *31*(5).

Foullon, C., C. J. Farrugia, A. Fazakerley, C. J. Owen, F. Gratton, and R. B. Torbert (2008), Evolution of Kelvin‐Helmholtz activity on the dusk flank magnetopause, *Journal of Geophysical Research: Space Physics*, *113*(A11).

Genestreti, K. J., X. Li, Y.-H. Liu, J. L. Burch, R. B. Torbert, S. A. Fuselier, T. Nakamura, B. L. Giles, D. J. Gershman, and R. E. Ergun (2022), On the origin of “patchy” energy conversion in electron diffusion regions, *Phys Plasmas*, *29*(8).

Gosling, J., and T. Phan (2013), Magnetic reconnection in the solar wind at current sheets associated with extremely small field shear angles, *The Astrophysical Journal Letters*, *763*(2), L39.

Hasegawa, H., M. Fujimoto, T.-D. Phan, H. Reme, A. Balogh, M. Dunlop, C. Hashimoto, and R. TanDokoro (2004), Transport of solar wind into Earth's magnetosphere through rolled-up Kelvin–Helmholtz vortices, *Nature*, *430*(7001), 755-758.

Hasegawa, H., M. Fujimoto, K. Takagi, Y. Saito, T. Mukai, and H. Rème (2006), Single‐spacecraft detection of rolled‐up Kelvin‐Helmholtz vortices at the flank magnetopause, *Journal of Geophysical Research: Space Physics*, *111*(A9).

Hasegawa, H., A. Retinò, A. Vaivads, Y. Khotyaintsev, M. André, T. Nakamura, W. L. Teh, B. Ö. Sonnerup, S. Schwartz, and Y. Seki (2009), Kelvin‐Helmholtz waves at the Earth's magnetopause: Multiscale development and associated reconnection, *Journal of Geophysical Research: Space*

*Physics*, *114*(A12).

Hu, S., F. Yang, Q. Lu, Q. Zhang, J. Xie, X. Gao, Y. Ke, Y. Shu, Y. Liu, and L. Sang (2026), Electron‐only magnetic reconnection in keda linear magnetized plasma (KLMP) device: Comparison between laboratory study and kinetic simulation, *Journal of Geophysical Research: Space Physics*, *131*(7), e2026JA035515.

Hwang, K. J., M. Kuznetsova, F. Sahraoui, M. Goldstein, E. Lee, and G. Parks (2011), Kelvin‐Helmholtz waves under southward interplanetary magnetic field, *Journal of Geophysical Research: Space Physics*, *116*(A8).

Kavosi, S., and J. Raeder (2015), Ubiquity of Kelvin–Helmholtz waves at Earth’s magnetopause, *Nat Commun*, *6*(1), 7019.

Kieokaew, R., C. Foullon, and B. Lavraud (2018), Four‐spacecraft magnetic curvature and vorticity analyses on Kelvin‐Helmholtz waves in MHD simulations, *Journal of geophysical research: Space physics*, *123*(1), 513-529.

Kokubun, S., T. Yamamoto, M. H. Acuña, K. Hayashi, K. Shiokawa, and H. Kawano (1994), The GEOTAIL magnetic field experiment, *J Geomagn Geoelectr*, *46*(1), 7-21.

Lau, Y., and C. Liu (1980), Stability of shear flow in a magnetized plasma, *Phys Fluids*, *23*(5), 939-941.

Li, T., W. Li, B. Tang, Y. V. Khotyaintsev, D. B. Graham, A. Ardakani, J. Burch, D. Gershman, B. Lavraud, and C. Russell (2023a), Kelvin‐Helmholtz waves and magnetic reconnection at the Earth's magnetopause under southward interplanetary magnetic field, *Geophys Res Lett*, *50*(20), e2023GL105539.

Li, W., M. Andre, Y. V. Khotyaintsev, A. Vaivads, D. B. Graham, S. Toledo‐Redondo, C. Norgren, P. Henri, C. Wang, and B. Tang (2016), Kinetic evidence of magnetic reconnection due to Kelvin‐Helmholtz waves, *Geophys Res Lett*, *43*(11), 5635-5643.

Li, W., X. Guo, and C. Wang (2012), Spatial distribution of Kelvin‐Helmholtz instability at low‐latitude boundary layer under different solar wind speed conditions, *Journal of Geophysical Research: Space Physics*, *117*(A8).

Li, X., C. Dong, H. Ji, C. Zhang, L. Wang, B. Giles, H. Zhou, R. Chen, and Y. Qi (2025), Observation of a knotted electron diffusion region in Earth's magnetotail reconnection, *Geophys Res Lett*, *52*(20), e2025GL117612.

Li, X., R. Wang, C. Huang, Q. Lu, S. Lu, J. Burch, and S. Wang (2022a), Energy Conversion and Partition in Plasma Turbulence Driven by Magnetotail Reconnection, *The Astrophysical Journal*, *936*(1), 34, doi:10.3847/1538-4357/ac84d7.

Li, X., R. Wang, and Q. Lu (2023b), Division of magnetic flux rope via magnetic reconnection observed in the magnetotail, *Geophys Res Lett*, *50*(1), e2022GL101084.

Li, X., R. Wang, Q. Lu, C. T. Russell, S. Lu, I. J. Cohen, R. Ergun, and S. Wang (2022b), Three-dimensional network of filamentary currents and super-thermal electrons during magnetotail magnetic reconnection, *Nat Commun*, *13*(1), 1-10, doi:10.1038/s41467-022-31025-9.

Lindqvist, P. A., et al. (2016), The Spin-Plane Double Probe Electric Field Instrument for MMS, *Space Sci Rev*, *199*(1-4), 137-165, doi:10.1007/s11214-014-0116-9.

Miura, A., and P. Pritchett (1982), Nonlocal stability analysis of the MHD Kelvin‐Helmholtz instability in a compressible plasma, *Journal of Geophysical Research: Space Physics*, *87*(A9), 7431-7444.

Mukai, T., S. Machida, Y. Saito, M. Hirahara, T. Terasawa, N. Kaya, T. Obara, M. Ejiri, and A. Nishida (1994), The low energy particle (LEP) experiment onboard the Geotail satellite, *J Geomagn Geoelectr*, *46*(8), 669-692.

Nakamura, T., K. Blasl, H. Hasegawa, T. Umeda, Y.-H. Liu, S. Peery, F. Plaschke, R. Nakamura, J. Holmes, and J. Stawarz (2022), Multi-scale evolution of Kelvin–Helmholtz waves at the Earth's magnetopause during southward IMF periods, *Phys Plasmas*, *29*(1).

Nakamura, T., and W. Daughton (2014), Turbulent plasma transport across the Earth's low‐latitude boundary layer, *Geophys Res Lett*, *41*(24), 8704-8712.

Nakamura, T., M. Fujimoto, and A. Otto (2008), Structure of an MHD‐scale Kelvin‐Helmholtz vortex: Two‐dimensional two‐fluid simulations including finite electron inertial effects, *Journal of Geophysical Research: Space Physics*, *113*(A9).

Nykyri, K., X. Ma, A. Dimmock, C. Foullon, A. Otto, and A. Osmane (2017), Influence of velocity fluctuations on the Kelvin‐Helmholtz instability and its associated mass transport, *Journal of Geophysical Research: Space Physics*, *122*(9), 9489-9512.

Øieroset, M., T. Phan, J. Gosling, M. Fujimoto, and V. Angelopoulos (2015), Electron and ion edges and the associated magnetic topology of the reconnecting magnetopause, *Journal of Geophysical Research: Space Physics*, *120*(11), 9294-9306.

Otto, A., and D. Fairfield (2000), Kelvin‐Helmholtz instability at the magnetotail boundary: MHD simulation and comparison with Geotail observations, *Journal of Geophysical Research: Space Physics*, *105*(A9), 21175-21190.

Papitashvili, N. E. a. K., Joseph H. (2020), OMNI 1-min Data Set, edited, Space Physics Data Facility, doi:10.48322/45BB-8792.

Phan, T. D., et al. (2018), Electron magnetic reconnection without ion coupling in Earth's turbulent magnetosheath, *Nature*, *557*(7704), 202-+, doi:10.1038/s41586-018-0091-5.

Pollock, C., et al. (2016), Fast Plasma Investigation for Magnetospheric Multiscale, *Space Sci Rev*, *199*(1-4), 331-406, doi:10.1007/s11214-016-0245-4.

Pritchett, P. (2008), Collisionless magnetic reconnection in an asymmetric current sheet, *Journal of Geophysical Research: Space Physics*, *113*(A6).

Pu, Z. Y., and M. G. Kivelson (1983), Kelvin: Helmholtz instability at the magnetopause: Solution for compressible plasmas, *Journal of Geophysical Research: Space Physics*, *88*(A2), 841-852.

Rice, R. C., K. Nykyri, X. Ma, and B. L. Burkholder (2022), Characteristics of Kelvin–Helmholtz waves as observed by the MMS from September 2015 to March 2020, *Journal of Geophysical Research: Space Physics*, *127*(3), e2021JA029685.

Russell, C. T., et al. (2016), The Magnetospheric Multiscale Magnetometers, *Space Sci Rev*, *199*(1-4), 189-256, doi:10.1007/s11214-014-0057-3.

Schwartz, S. J. (1998), Shock and discontinuity normals, Mach numbers, and related parameters, *ISSI Scientific Reports Series*, *1*, 249-270.

Shay, M., T. Phan, C. Haggerty, M. Fujimoto, J. Drake, K. Malakit, P. Cassak, and M. Swisdak (2016), Kinetic signatures of the region surrounding the X line in asymmetric (magnetopause) reconnection, *Geophys Res Lett*, *43*(9), 4145-4154.

Shi, P., E. E. Scime, M. H. Barbhuiya, P. A. Cassak, S. Adhikari, M. Swisdak, and J. E. Stawarz (2023), Using direct laboratory measurements of electron temperature anisotropy to identify the heating mechanism in electron-only guide field magnetic reconnection, *Phys Rev Lett*, *131*(15), 155101.

Shue, J. H., P. Song, C. Russell, J. Steinberg, J. Chao, G. Zastenker, O. Vaisberg, S. Kokubun, H. Singer, and T. Detman (1998), Magnetopause location under extreme solar wind conditions, *Journal of Geophysical Research: Space Physics*, *103*(A8), 17691-17700.

Sibeck, D. (1990), A model for the transient magnetospheric response to sudden solar wind dynamic pressure variations, *Journal of Geophysical Research: Space Physics*, *95*(A4), 3755-3771.

Sibeck, D. G., and S. H. Lee (2024), A pressure pulse‐driven transient magnetospheric event, *Journal of Geophysical Research: Space Physics*, *129*(6), e2024JA032468.

Sonnerup, B. U., and M. Scheible (1998), Minimum and maximum variance analysis, *Analysis methods for multi-spacecraft data*, *1*, 185-220.

Stawarz, J., J. Eastwood, T. Phan, I. Gingell, P. Pyakurel, M. Shay, S. Robertson, C. Russell, and O. Le Contel (2022), Turbulence-driven magnetic reconnection and the magnetic correlation length:

Observations from Magnetospheric Multiscale in Earth's magnetosheath, *Phys Plasmas*, *29*(1).

Sundberg, T., S. A. Boardsen, J. A. Slavin, B. J. Anderson, H. Korth, T. H. Zurbuchen, J. M. Raines, and S. C. Solomon (2012), MESSENGER orbital observations of large‐amplitude Kelvin‐Helmholtz waves at Mercury's magnetopause, *Journal of Geophysical Research: Space Physics*, *117*(A4).

Swisdak, M. (2016), Quantifying gyrotropy in magnetic reconnection, *Geophys Res Lett*, *43*(1), 43-49, doi:10.1002/2015GL066980.

Walker, A. (1981), The Kelvin-Helmholtz instability in the low-latitude boundary layer, *Planet Space Sci*, *29*(10), 1119-1133.

Wang, H. W., B. B. Tang, W. Li, Y. C. Zhang, D. B. Graham, Y. V. Khotyaintsev, C. H. Gao, X. C. Guo, and C. Wang (2023), Electron dynamics in the electron current sheet during strong guide‐field reconnection, *Geophys Res Lett*, *50*(10), e2023GL103046.

Wang, R., Q. Lu, R. Nakamura, W. Baumjohann, C. Huang, C. T. Russell, J. Burch, C. J. Pollock, D. Gershman, and R. Ergun (2018), An electron‐scale current sheet without bursty reconnection signatures observed in the near‐Earth tail, *Geophys Res Lett*, *45*(10), 4542-4549.

Wang, R., R. Nakamura, Q. Lu, W. Baumjohann, R. Ergun, J. Burch, M. Volwerk, A. Varsani, T. Nakamura, and W. Gonzalez (2017), Electron-scale quadrants of the hall magnetic field observed by the magnetospheric multiscale spacecraft during asymmetric reconnection, *Phys Rev Lett*, *118*(17), 175101.

Wang, S., R. Wang, Q. Lu, H. Fu, and S. Wang (2020), Direct evidence of secondary reconnection inside filamentary currents of magnetic flux ropes during magnetic reconnection, *Nat Commun*, *11*(1), 3964.

Wang, S., R. Wang, Q. Lu, C. Russell, R. Ergun, and S. Wang (2021), Large‐scale parallel electric field colocated in an extended electron diffusion region during the magnetosheath magnetic reconnection, *Geophys Res Lett*, *48*(23), e2021GL094879.

Wilder, V., R. Ergun, J. Burch, N. Ahmadi, S. Eriksson, T. e. Phan, K. Goodrich, J. Shuster, A. Rager, and R. Torbert (2018), The role of the parallel electric field in electron‐scale dissipation at reconnecting currents in the magnetosheath, *Journal of Geophysical Research: Space Physics*, *123*(8), 6533-6547.

Wilder, V., A. King, D. Gove, S. Eriksson, N. Ahmadi, T. Workman, R. Ergun, J. Burch, R. Torbert, and B. Giles (2023), The occurrence and prevalence of magnetic reconnection in the Kelvin‐Helmholtz instability under various solar wind conditions, *Journal of Geophysical Research: Space Physics*, *128*(10), e2023JA031583.

Yan, M., J. Lei, N. Terada, B. Zhang, T. Dang, R. Sakata, S. Sakai, and Y. Ma (2026), Asymmetrically distributed Kelvin‐Helmholtz instability at Venusian Magnetosphere, *Geophys Res Lett*, *53*(7), e2026GL121691.

Zhang, C., C. Dong, X. Li, H.-W. Shen, J. Halekas, T. Phan, C. Mazelle, Y. Harada, H. Zhou, and J. Gao (2026a), Direct Observations of Magnetic Reconnection in the Solar Wind Current Sheets near Mars, *The Astrophysical Journal Letters*, *1004*(2), L45.

Zhang, C., C. Dong, G. Poh, J. Halekas, X. Ma, R. Suranga, K. G. Hanley, H.-W. Shen, H. Zhou, and X. Li (2026b), Simultaneous Mars-orbit observations reveal Kelvin-Helmholtz instability–driven bulk atmospheric ion escape, *Science advances*, *12*(31), eaed9072.

Zhou, M., H. Y. Man, X. H. Deng, Y. Pang, Y. Khotyaintsev, G. Lapenta, Y. Y. Yi, Z. H. Zhong, and W. Q. Ma (2021), Observations of Secondary Magnetic Reconnection in the Turbulent Reconnection Outflow, *Geophys Res Lett*, *48*(4), doi:10.1029/2020GL091215.